\documentclass[11pt,a4paper]{article}
\ifdefined\pdfoutput\pdfoutput=1\fi

\usepackage{iftex}
\usepackage[T1]{fontenc}
\ifPDFTeX\usepackage[utf8]{inputenc}\fi
\usepackage{lmodern}

\usepackage[margin=24mm]{geometry}
\usepackage{amsmath,amssymb,amsthm,mathtools}
\usepackage{microtype,booktabs,array,xcolor}
\PassOptionsToPackage{hyphens}{url}
\usepackage[unicode,colorlinks=true,linkcolor=blue!40!black,citecolor=blue!40!black,urlcolor=blue!40!black]{hyperref}
\hypersetup{
  pdftitle={Partition-Rank Bounds for Adversarial Half-Duplex Communication and the Complexity of Inner Product},
  pdfauthor={Timur Kuptsov}
}

\allowdisplaybreaks

\newtheorem{theorem}{Theorem}[section]
\newtheorem{lemma}[theorem]{Lemma}

\theoremstyle{definition}
\newtheorem{definition}[theorem]{Definition}
\newtheorem{example}[theorem]{Example}
\newtheorem{remark}[theorem]{Remark}

\newcommand{\F}{\mathbb{F}_2}
\newcommand{\K}{\mathbb{K}}
\newcommand{\Lfield}{\mathbb{L}}
\newcommand{\R}{\mathbb{R}}
\newcommand{\CC}{\mathrm{CC}}
\newcommand{\Ca}{C_{\mathrm{a}}^{\mathrm{hd}}}
\newcommand{\Ch}{C_{\mathrm{h}}^{\mathrm{hd}}}
\newcommand{\IP}{\mathrm{IP}}
\newcommand{\EQ}{\mathrm{EQ}}
\newcommand{\DISJ}{\mathrm{DISJ}}
\newcommand{\GT}{\mathrm{GT}}
\newcommand{\rk}{\operatorname{rank}}
\newcommand{\1}{\mathbf{1}}
\newcommand{\actr}{\mathsf{r}}
\newcommand{\acts}{\mathsf{s}}

\newcommand{\send}{\mathrm{send}}
\newcommand{\receive}{\mathrm{receive}}
\newcommand{\Act}{\mathrm{Act}}
\newcommand{\Pset}{\mathcal{P}}
\newcommand{\Qset}{\mathcal{Q}}
\newcommand{\outA}{o_{\mathrm A}}
\newcommand{\outB}{o_{\mathrm B}}
\newcommand{\tr}{^{\mathsf T}}
\title{Partition-Rank Bounds for Adversarial Half-Duplex Communication\\
and the Complexity of Inner Product}
\author{Timur Kuptsov\\\small Faculty of Mechanics and Mathematics, M.~V.~Lomonosov Moscow State University\\\small\texttt{timur.kuptcov@math.msu.ru}}
\date{December 2026}

\begin{document}
\maketitle

\begin{abstract}
Let $f\colon X\times Y\to Z$ be a total function on finite nonempty sets,
let $I_z(f)$ denote the $\{0,1\}$-indicator matrix of $f^{-1}(z)$, and let
$\Ca(f)$ be the deterministic half-duplex communication complexity of $f$
against a malicious adversary. We give a short, elementary proof of the
partition-rank lower bound
\[
  \sum_{z\in Z}\rk_{\R} I_z(f)\le 2^{\Ca(f)},
\]
which extends to ranks over an arbitrary field. With each round of a
protocol we associate a real matrix indexed by the players' reachable local
states and lift it to the next round using a one-parameter rank-two witness
matrix on local events. Choosing a single positive integer parameter per
round keeps a witness minor of maximum order nonzero in every color class
simultaneously, so the sum of color-class ranks never decreases while the
rank of the full matrix at most doubles.

As an immediate consequence, for every $n\ge 1$ the Boolean inner product
$\IP_n(x,y)=\bigoplus_{j=1}^n x_j y_j$ satisfies
\[
  \Ca(\IP_n)=n+1.
\]
\end{abstract}
\noindent\textbf{Keywords:} communication complexity, half-duplex channel,
malicious adversary, rank method, matrix rank, inner product.\\
\textbf{Mathematics Subject Classification (2020):} 68Q17, 94A05, 15A03.

\section{Introduction}\label{sec:intro}

Let $X,Y,Z$ be finite nonempty sets and let $f\colon X\times Y\to Z$ be a
total function. Alice holds an input $x\in X$, Bob holds $y\in Y$, and both
players wish to determine the value $f(x,y)$, which we refer to as the
\emph{color} of the cell $(x,y)$. For each $z\in Z$, define the indicator
matrix $I_z(f)\in\{0,1\}^{X\times Y}$ and the real partition rank $\Phi(f)$
by
\[
  I_z(f)[x,y]=\1[f(x,y)=z],\qquad
  \Phi(f)=\sum_{z\in Z}\rk_{\R} I_z(f).
\]
Unless another field is specified explicitly, all matrix ranks below are
taken over $\R$.

In Yao's classical deterministic model~\cite{Yao79}, one player speaks in
each round while the other listens, and a protocol of depth $h$ partitions
$X\times Y$ into at most $2^h$ monochromatic combinatorial rectangles.
Because the indicator matrix of every nonempty rectangle has rank one,
summing the rectangle indicators within each color class $z\in Z$ and
applying subadditivity of matrix rank yields the classical Mehlhorn--Schmidt
bound~\cite{MS82}:
\begin{equation}\label{eq:classical}
  \Phi(f)\le 2^{\CC(f)},
\end{equation}
where $\CC(f)$ denotes the classical deterministic communication complexity
of $f$.

Motivated by circuit-depth lower bounds and the Karchmer--Raz--Wigderson
conjecture, Hoover, Impagliazzo, Mihajlin, and Smal~\cite{HIMS18} introduced
half-duplex communication, modeling two-party interaction over a single
shared walkie-talkie channel. In each synchronized round, Alice and Bob
independently choose whether to send a bit ($0$ or $1$) or to receive. If
exactly one player sends and the other receives, the transmitted bit is
delivered as in a classical round. If both players send simultaneously, a
collision occurs: both bits are lost, and neither sender learns the other's
action. If both players choose to receive, the round is \emph{silent}. In
the \emph{malicious-adversary} model~\cite{HIMS18,DV25}, a malicious
adversary resolves each silent round by delivering an arbitrary pair of
possibly distinct bits $(c_A,c_B)\in\{0,1\}^2$, sending $c_A$ to Alice and
$c_B$ to Bob, and the protocol is required to output $f(x,y)$ at both
players under every sequence of adversarial choices. We write $\Ca(f)$ for
the minimum worst-case depth of such a protocol (formal definitions are
given in Section~\ref{sec:model}).

Every total function satisfies $\frac{1}{2}\CC(f)\le \Ca(f)\le \CC(f)$~\cite{HIMS18},
and recent constructions show that $\Ca(f)$ can be strictly smaller than
$\CC(f)$ even for total functions~\cite{DV25} and total Boolean predicates
with a linear gap~\cite{KupSep,DekFool}. At the same time, proving tight
lower bounds on $\Ca(f)$ is complicated by the loss of rectangle structure:
because silent rounds branch over four adversarial bit pairs and collisions
erase transmitted bits, a single input pair $(x,y)$ can traverse many pairs
of local histories, and the set of inputs reaching a fixed leaf need not be
a rectangle.

Our main theorem shows that, despite the absence of a monochromatic
rectangle partition, the Mehlhorn--Schmidt partition-rank bound~\eqref{eq:classical}
carries over to $\Ca(f)$ without any loss in the base of the exponent.

\begin{theorem}[Universal partition-rank bound]\label{thm:rank}
Every total function $f\colon X\times Y\to Z$ satisfies
\begin{equation}\label{eq:rank}
  \Phi(f)=\sum_{z\in Z}\rk_{\R} I_z(f)\le 2^{\Ca(f)}.
\end{equation}
\end{theorem}

Because $I_{(z_1,z_2)}(f_1\times f_2)=I_{z_1}(f_1)\otimes I_{z_2}(f_2)$ and
matrix rank is multiplicative under the Kronecker product, the functional
$\Phi$ satisfies $\Phi(f_1\times f_2)=\Phi(f_1)\Phi(f_2)$; in particular,
$\Ca(f^k)\ge\lceil k\log_2\Phi(f)\rceil$ for every $k$-fold direct power
$f^k$. As shown in Remark~\ref{rem:fields}, the proof of
Theorem~\ref{thm:rank} is purely algebraic and yields the same bound with
$\rk_{\K} I_z(f)$ over any field $\K$.

Our motivating application is the Boolean inner product
$\IP_n\colon\F^n\times\F^n\to\F$, defined by
$\IP_n(x,y)=\bigoplus_{j=1}^n x_j y_j$. In~\cite{KupComp} and independently
in Dektiarev~\cite{Dek26}, one-round event-compatibility matrices of rank
two were used to bound the size of triangular (ordered) fooling sets by
$2^{\Ca(f)}$, establishing $\Ca(\EQ_n)=\Ca(\DISJ_n)=\Ca(\GT_n)=n+1$ for
equality, disjointness, and greater-than. However, as observed
in~\cite{KupComp,Dek26}, the indicator matrices of $\IP_n$ have $\F$-ranks
$n$ and $n+1$, so every triangular fooling set for $\IP_n$ has size at most
$2n+1$, yielding only a logarithmic lower bound; prior to the present work,
the best lower bound was $\Ca(\IP_n)\ge n/\log_2(7/3)\approx 0.8181\,n$ via
round elimination~\cite{HIMS18} (an earlier $\ge n$ claim in the conference
version of~\cite{HIMS18} was retracted in its revised full version).

Over $\R$, inner product also illustrates why summing the ranks of both
color classes in~\eqref{eq:rank} is essential: any single $2^n\times 2^n$
matrix has rank at most $2^n$, which does not rule out an $n$-round
protocol, whereas $\rk_{\R} I_0(\IP_n)+\rk_{\R} I_1(\IP_n)=2^n+(2^n-1)=2^{n+1}-1>2^n$.

\begin{theorem}[Exact half-duplex complexity of inner product]\label{thm:ip}
For every integer $n\ge 1$,
\begin{equation}\label{eq:ip}
  \Ca(\IP_n)=n+1.
\end{equation}
\end{theorem}

\paragraph{Overview of the simplified proof.}
An earlier version of this preprint (\texttt{arXiv:2612.08843v1}) proved
Theorems~\ref{thm:rank} and~\ref{thm:ip} by assigning round-dependent
witness matrices $M(1-\varepsilon_t(\delta))$ with nested scales
$\varepsilon_t(\delta)=\delta^{2^{t-1}}$ so as to suppress poles of order
$1/\varepsilon_t$ from silent rounds, and passing to the limit
$\delta\to 0^+$. Here we replace that multiscale analytic argument with a
direct round-by-round algebraic induction.

The idea is simple. At round $i=0$, we start with the all-ones matrix
$A^{(0)}$ on $X\times Y$: the full matrix has rank $1$, whereas the ranks of
its color restrictions $A^{(0)}_z=I_z(f)$ sum to $\Phi(f)$. After the final
round $i=h$, correctness of the protocol forces the players' outputs on
every reachable pair of states to coincide with the input color, so
permuting rows and columns by output turns the terminal matrix $A^{(h)}$
into a block-diagonal matrix whose diagonal blocks are precisely the
nonzero parts of the color matrices $A^{(h)}_z$. At the end of the protocol,
the overall rank and the sum of color-class ranks therefore coincide. Thus
it suffices to advance from level $i$ to level $i+1$ so that the overall
rank at most doubles ($\rk A^{(i+1)}\le 2\rk A^{(i)}$) while no color-class
rank drops ($\rk A^{(i+1)}_z\ge \rk A^{(i)}_z$ for all $z\in Z$). We achieve
this in Section~\ref{sec:step} by lifting $A^{(i)}$ via a rank-two event
matrix $M_t$ depending on a single parameter $t>0$; summing sibling rows and
columns cancels all $1/t$ poles from silent rounds and produces an affine
perturbation $A^{(i)}_z+t P A^{(i)}_z Q$, so a single integer
$t\in\{1,\dots,\rho(A^{(i)})+1\}$ keeps one maximum-order minor nonzero for
every color $z\in Z$ simultaneously.

\section{Half-duplex protocols and compatible events}\label{sec:model}

We follow the formalization of half-duplex protocols in~\cite{HIMS18,DV25,KupComp},
restricting attention to total functions $f\colon X\times Y\to Z$.

A deterministic \emph{half-duplex protocol} $\Pi=(T_A,T_B)$ consists of two
finite rooted decision trees, $T_A$ for Alice and $T_B$ for Bob. Each
internal node $u$ of $T_A$ is equipped with an action function
$X\to\Act$, and each internal node $v$ of $T_B$ with an action function
$Y\to\Act$, where
\[
  \Act=\{\send(0),\,\send(1),\,\receive\}.
\]
Write $\acts_a$ for the local event of sending bit $a\in\{0,1\}$ and
$\actr_a$ for the local event of receiving bit $a\in\{0,1\}$. Every internal
node of $T_A$ and $T_B$ has four outgoing edges labeled bijectively by the
event alphabet
\[
  E=\{\acts_0,\,\acts_1,\,\actr_0,\,\actr_1\}.
\]

On an input pair $(x,y)\in X\times Y$, both players start at the roots of
their trees. In each round, while neither player has reached a leaf, Alice
and Bob simultaneously select actions $\alpha\in\Act$ and $\beta\in\Act$
determined by their current nodes and respective inputs $x$ and $y$:
\begin{enumerate}
  \item if one player chooses $\send(a)$ and the other chooses $\receive$,
  the sender observes $\acts_a$ and the receiver observes $\actr_a$
  (a \emph{normal} round);
  \item if Alice chooses $\send(a)$ and Bob chooses $\send(b)$, Alice
  observes $\acts_a$ and Bob observes $\acts_b$ (a \emph{collision} or
  \emph{spent} round: both bits are lost, and neither sender is notified of
  whether the other sent or received);
  \item if both players choose $\receive$ (a \emph{silent} round), a
  malicious adversary chooses an arbitrary ordered pair
  $(c_A,c_B)\in\{0,1\}^2$, delivering $\actr_{c_A}$ to Alice and
  $\actr_{c_B}$ to Bob.
\end{enumerate}
At the end of the round, each player follows the outgoing edge labeled by
their observed event, so a node at depth $i$ is uniquely identified by the
sequence of events (the player's \emph{local history}) along the path from
the root.

A run terminates as soon as at least one player reaches a leaf. In a
standard protocol, each leaf of $T_A$ and $T_B$ carries a constant output
label in $Z$. As in~\cite{DV25,KupComp}, our lower bound applies more
generally to \emph{local-output protocols}, in which each leaf $\ell$ of
$T_A$ is labeled by a function $X\to Z$ (so Alice outputs a value depending
on both $x$ and $\ell$) and each leaf $\ell'$ of $T_B$ is labeled by a
function $Y\to Z$ (for total functions, local-output and constant-output
complexities coincide~\cite[Lemma~3]{DV25}). A protocol \emph{computes} $f$
against a malicious adversary if, for every $(x,y)\in X\times Y$ and every
sequence of adversarial choices in silent rounds, Alice and Bob reach leaves
simultaneously and both output $f(x,y)$. The \emph{depth} of $\Pi$ is the
maximum height of $T_A$ and $T_B$, and $\Ca(f)$ denotes the minimum depth of
a protocol computing $f$.

Without loss of generality, we may assume that all root-to-leaf paths in
$T_A$ and $T_B$ have the exact same length $h$: replace every leaf at depth
$i<h$ by a complete $4$-ary subtree of height $h-i$ whose internal nodes
always select $\send(0)$ and whose leaves all inherit the original leaf's
output function. Because $f$ is total, on every input pair $(x,y)\in X\times Y$
and every valid run of the original protocol, Alice and Bob reach leaves at
the same round $i\le h$; they therefore enter their appended subtrees
simultaneously, execute $h-i$ deterministic $\send(0)$ collisions with no
further silent rounds, and terminate together at depth $h$ with output
$f(x,y)$.

Two events $e,d\in E$ (one for Alice and one for Bob) are \emph{compatible}
if $(e,d)$ can occur in a single round under some pair of actions. Ordering
$E$ as $(\acts_0,\acts_1,\actr_0,\actr_1)$, the one-round compatibility
matrix is
\begin{equation}\label{eq:compat}
  K=\begin{pmatrix}
    1&1&1&0\\
    1&1&0&1\\
    1&0&1&1\\
    0&1&1&1
  \end{pmatrix},
\end{equation}
where $K[e,d]=1$ indicates compatibility. Only the four mismatched
send--receive pairs $(\acts_0,\actr_1)$, $(\acts_1,\actr_0)$,
$(\actr_0,\acts_1)$, and $(\actr_1,\acts_0)$ are incompatible; all four
receive--receive pairs $(\actr_a,\actr_b)$ are compatible because the
malicious adversary may deliver independent bits.

For an action $\gamma\in\Act$, let $E(\gamma)\subseteq E$ denote the set of
local events consistent with choosing $\gamma$:
\begin{equation}\label{eq:events}
  E(\send(0))=\{\acts_0\},\qquad
  E(\send(1))=\{\acts_1\},\qquad
  E(\receive)=\{\actr_0,\actr_1\}.
\end{equation}
Notice that the three sets~\eqref{eq:events} partition $E$. Identify each
node of $T_A$ or $T_B$ at depth $i$ with the word $\sigma\in E^i$ of events
along the path from the root. A prefix $\sigma=(\sigma_1,\dots,\sigma_i)\in E^i$
in $T_A$ is \emph{consistent with input} $x$ if at every step $1\le j\le i$
the event $\sigma_j$ belongs to $E(\alpha_j)$, where $\alpha_j$ is Alice's
prescribed action on $x$ at the prefix $(\sigma_1,\dots,\sigma_{j-1})$;
consistency of $\tau\in E^i$ with $y$ in $T_B$ is defined analogously. Two
prefixes $\sigma,\tau\in E^i$ are \emph{compatible} if
$K[\sigma_j,\tau_j]=1$ for every $1\le j\le i$.

\begin{lemma}[Realization of compatible prefixes~{\cite{KupComp}}]\label{lem:real}
Let $(T_A,T_B)$ be a half-duplex protocol whose paths all have length $h$,
and let $0\le i\le h$. For any $(x,y)\in X\times Y$ and any prefixes
$\sigma,\tau\in E^i$ consistent with $x$ and $y$, respectively, there exists
a run on $(x,y)$ following $\sigma$ and $\tau$ in the first $i$ rounds if
and only if $\sigma$ and $\tau$ are compatible.
\end{lemma}
\begin{proof}
Necessity is immediate from the channel rules in each round. For
sufficiency, we argue by induction on $j=0,1,\dots,i$ that some adversarial
strategy realizes the length-$j$ prefixes of $\sigma$ and $\tau$. The base
$j=0$ holds trivially at the roots. Suppose the first $j<i$ rounds have
reached $(\sigma_1,\dots,\sigma_j)$ and $(\tau_1,\dots,\tau_j)$, fixing the
round-$(j+1)$ actions $\alpha$ on $x$ and $\beta$ on $y$. By input
consistency, $\sigma_{j+1}\in E(\alpha)$ and $\tau_{j+1}\in E(\beta)$. If at
least one player sends, then $E(\alpha)\times E(\beta)$ contains a unique
compatible pair of events, which matches both the deterministic channel
outcome and (since $K[\sigma_{j+1},\tau_{j+1}]=1$) the pair
$(\sigma_{j+1},\tau_{j+1})$. If $\alpha=\beta=\receive$, then
$(\sigma_{j+1},\tau_{j+1})=(\actr_{c_A},\actr_{c_B})$ for some
$(c_A,c_B)\in\{0,1\}^2$, which the malicious adversary is free to deliver.
\end{proof}

\section{Reducing the rank bound to one round}\label{sec:rank}

Fix a local-output protocol $(T_A,T_B)$ of uniform depth $h$ computing $f$
against a malicious adversary.

For $0\le i\le h$, a \emph{local state} of Alice at level $i$ is a pair
$p=(x,\sigma)$ where $x\in X$ and $\sigma\in E^i$ is a prefix of length $i$
consistent with $x$; similarly, a local state of Bob at level $i$ is a pair
$q=(y,\tau)$ where $y\in Y$ and $\tau\in E^i$ is consistent with $y$. Denote
the sets of level-$i$ states by $\Pset_i$ and $\Qset_i$. For $0\le i<h$,
write $\alpha(p)\in\Act$ and $\beta(q)\in\Act$ for the actions prescribed in
round $i+1$ at states $p$ and $q$, and write $p\cdot e=(x,\sigma e)$ and
$q\cdot d=(y,\tau d)$ for one-step extensions. Then
\begin{align}
  \Pset_0&=X\times\{\varepsilon\},&
  \Pset_{i+1}&=\bigl\{p\cdot e \;\big|\; p\in\Pset_i,\ e\in E(\alpha(p))\bigr\},
  \label{eq:alice}\\
  \Qset_0&=Y\times\{\varepsilon\},&
  \Qset_{i+1}&=\bigl\{q\cdot d \;\big|\; q\in\Qset_i,\ d\in E(\beta(q))\bigr\},
  \label{eq:bob}
\end{align}
where $\varepsilon$ denotes the empty word. Because each state records the
input together with the entire history prefix, every state in $\Pset_{i+1}$
(respectively, $\Qset_{i+1}$) has a unique parent in $\Pset_i$
(respectively, $\Qset_i$), and $1\le |E(\gamma)|\le 2$ ensures that
$\Pset_i$ and $\Qset_i$ are nonempty at all levels.

A state pair $(p,q)=\bigl((x,\sigma),(y,\tau)\bigr)\in\Pset_i\times\Qset_i$
is called \emph{reachable} if some adversarial run on $(x,y)$ places Alice
in state $p$ and Bob in state $q$ after $i$ rounds. Because input
consistency is built into the definition of $\Pset_i$ and $\Qset_i$,
Lemma~\ref{lem:real} characterizes reachability purely by roundwise
compatibility of $\sigma$ and $\tau$. In particular, for any $(p,q)\in\Pset_i\times\Qset_i$
and any $e\in E(\alpha(p))$, $d\in E(\beta(q))$,
\begin{equation}\label{eq:reachable}
  (p\cdot e,\,q\cdot d)\text{ is reachable}
  \quad\Longleftrightarrow\quad
  (p,q)\text{ is reachable and }K[e,d]=1.
\end{equation}

We consider real matrices $A\in\R^{\Pset_i\times\Qset_i}$ whose rows and
columns are indexed by the level-$i$ states. Every cell
$(p,q)=\bigl((x,\sigma),(y,\tau)\bigr)$ inherits the color
$c(p,q)=f(x,y)\in Z$ of its underlying input pair; in particular,
$c(p\cdot e,q\cdot d)=c(p,q)$ for all extensions.

\begin{definition}[Admissible matrix and color decomposition]\label{def:matrix}
A matrix $A\in\R^{\Pset_i\times\Qset_i}$ is \emph{admissible} at level $i$
if $A[p,q]=0$ whenever $(p,q)$ is unreachable. For each $z\in Z$, define the
color-$z$ slice $A_z\in\R^{\Pset_i\times\Qset_i}$ and the color-rank sum
$\rho(A)$ by
\begin{equation}\label{eq:color}
  A_z[p,q]=
  \begin{cases}
    A[p,q],&\text{if }c(p,q)=z,\\
    0,&\text{if }c(p,q)\ne z,
  \end{cases}
  \qquad
  \rho(A)=\sum_{z\in Z}\rk A_z.
\end{equation}
\end{definition}

Note that $A=\sum_{z\in Z} A_z$, and reachable entries of $A$ may carry
arbitrary real weights (positive, negative, or zero); these weights serve
only as an auxiliary linear-algebraic bookkeeping device on top of the fixed
protocol $(T_A,T_B)$.

\begin{lemma}[One-round rank step]\label{lem:step}
Let $0\le i<h$. For every admissible matrix $A\in\R^{\Pset_i\times\Qset_i}$
at level $i$, there exists an admissible matrix
$B\in\R^{\Pset_{i+1}\times\Qset_{i+1}}$ at level $i+1$ such that
\begin{equation}\label{eq:step}
  \rk B\le 2\rk A
  \qquad\text{and}\qquad
  \rk B_z\ge \rk A_z\quad\text{for all }z\in Z.
\end{equation}
\end{lemma}

Before proving Lemma~\ref{lem:step}, let us see how it immediately implies
Theorem~\ref{thm:rank}.

\begin{proof}[Proof of Theorem~\ref{thm:rank} from Lemma~\ref{lem:step}]
Take $h=\Ca(f)$ and fix an optimal protocol of uniform depth $h$. At level
$i=0$, identify $\Pset_0$ with $X$ and $\Qset_0$ with $Y$, and let
$A^{(0)}\in\R^{\Pset_0\times\Qset_0}$ be the all-ones matrix. Every pair in
$\Pset_0\times\Qset_0$ is reachable in zero rounds, so $A^{(0)}$ is
admissible and satisfies
\[
  \rk A^{(0)}=1,\qquad
  A^{(0)}_z=I_z(f)\quad(z\in Z),\qquad
  \rho(A^{(0)})=\Phi(f).
\]
Applying Lemma~\ref{lem:step} successively for $i=0,1,\dots,h-1$ produces
admissible matrices $A^{(1)},\dots,A^{(h)}$ satisfying
$\rk A^{(h)}\le 2^h\rk A^{(0)}=2^h$ and
$\rho(A^{(h)})\ge\rho(A^{(0)})=\Phi(f)$.

We claim that at the final level $h$, the rank of $A^{(h)}$ equals
$\rho(A^{(h)})$. Discard all identically zero rows and identically zero
columns of $A^{(h)}$; because every zero row or column of $A^{(h)}$ is also
zero in each color slice $A^{(h)}_z$, this affects neither $\rk A^{(h)}$ nor
any $\rk A^{(h)}_z$. (Since $X,Y$ are nonempty, $\Phi(f)\ge 1$, so
$\rho(A^{(h)})\ge 1$ and $A^{(h)}$ is nonzero.)

At level $h$, every remaining row $p=(x,\sigma)\in\Pset_h$ determines a
definite local output $\outA(p)\in Z$ of Alice, and every remaining column
$q=(y,\tau)\in\Qset_h$ determines a definite local output $\outB(q)\in Z$ of
Bob. By admissibility of $A^{(h)}$ and correctness of the protocol,
\[
  A^{(h)}[p,q]\ne 0
  \quad\Longrightarrow\quad
  (p,q)\text{ is reachable}
  \quad\Longrightarrow\quad
  \outA(p)=\outB(q)=c(p,q).
\]
In particular, every remaining row $p$ contains at least one nonzero entry,
so its output $\outA(p)$ also occurs as $\outB(q)$ on some remaining column
$q$, and vice versa. Ordering the remaining rows and columns by their
outputs $z_1,\dots,z_m\in Z$ (omitting outputs that do not appear), we see
that all off-diagonal blocks ($\outA(p)\ne\outB(q)$) of $A^{(h)}$ vanish, so
$A^{(h)}$ takes the block-diagonal form
\begin{equation}\label{eq:terminal}
  \begin{pmatrix}
    T_{z_1}&0&\cdots&0\\
    0&T_{z_2}&\cdots&0\\
    \vdots&\vdots&\ddots&\vdots\\
    0&0&\cdots&T_{z_m}
  \end{pmatrix}.
\end{equation}
Furthermore, every nonzero entry inside the diagonal block $T_{z_j}$
($\outA(p)=\outB(q)=z_j$) satisfies $c(p,q)=z_j$, whereas no nonzero entry
of $A^{(h)}$ of color $z_j$ can lie outside $T_{z_j}$. Under the same row
and column permutations, $A^{(h)}_{z_j}$ therefore has $T_{z_j}$ as its sole
nonzero block (and $A^{(h)}_z=0$ for absent outputs $z$), whence
$\rk T_{z_j}=\rk A^{(h)}_{z_j}$. Because the rank of a block-diagonal matrix
(even with rectangular blocks) equals the sum of the ranks of its diagonal
blocks, we conclude that
\[
  \Phi(f)=\rho(A^{(0)})\le \rho(A^{(h)})
  =\sum_{j=1}^m \rk T_{z_j}
  =\rk A^{(h)}\le 2^h=2^{\Ca(f)}.\qedhere
\]
\end{proof}

\section{Proof of the one-round lemma}\label{sec:step}

Following~\cite{KupComp}, we lift an admissible matrix from level $i$ to
level $i+1$ using a real $4\times 4$ matrix on local events whose zero
pattern matches that of the compatibility matrix $K$ in~\eqref{eq:compat}.

\begin{definition}[Rank witness]\label{def:witness}
A \emph{rank witness} is a matrix $M\in\R^{E\times E}$ such that
\[
  M[e,d]=0\quad\Longleftrightarrow\quad K[e,d]=0
  \qquad(e,d\in E).
\]
Compatible event pairs may carry arbitrary nonzero real weights, including
negative ones.
\end{definition}

Fix $0\le i<h$ and an admissible matrix $A\in\R^{\Pset_i\times\Qset_i}$. We
shall use a single rank witness $M$ across the entire round, normalizing to
$1$ the weights of the four normal-round event pairs in which one player
sends and the other receives. In the event order
$(\acts_0,\acts_1,\actr_0,\actr_1)$, any such witness has the $2\times 2$
block form
\begin{equation}\label{eq:form}
  M=
  \begin{array}{c|cc|cc}
          &\acts_0&\acts_1&\actr_0&\actr_1\\ \hline
   \acts_0&c_{00}&c_{01}&1&0\\
   \acts_1&c_{10}&c_{11}&0&1\\ \hline
   \actr_0&1&0&\ell_{00}&\ell_{01}\\
   \actr_1&0&1&\ell_{10}&\ell_{11}
  \end{array}
  \qquad\text{or concisely}\qquad
  M=\begin{pmatrix}C&I\\ I&L\end{pmatrix},
\end{equation}
where $I$ is the $2\times 2$ identity matrix, $C$ assigns weights to
simultaneous-send collisions, $L$ assigns weights to silent rounds, and all
eight entries of $C$ and $L$ are required to be nonzero.

\paragraph{Lifting $A$ to the next level and bounding $\rk B$.}
Abbreviate $E_p=E(\alpha(p))$ for $p\in\Pset_i$ and $F_q=E(\beta(q))$ for
$q\in\Qset_i$. In view of~\eqref{eq:alice}--\eqref{eq:bob}, we expand each
cell $(p,q)$ of $A$ into an $|E_p|\times|F_q|$ block of $B\in\R^{\Pset_{i+1}\times\Qset_{i+1}}$
by setting
\begin{equation}\label{eq:lift}
  B[p\cdot e,\,q\cdot d]=A[p,q]\,M[e,d]
  \qquad(p\in\Pset_i,\ e\in E_p,\ q\in\Qset_i,\ d\in F_q).
\end{equation}
Because every level-$(i+1)$ state has a unique parent at level $i$,
equation~\eqref{eq:lift} defines every entry of $B$ unambiguously. Moreover,
if $B[p\cdot e,q\cdot d]\ne 0$, then $A[p,q]\ne 0$ (so $(p,q)$ is reachable)
and $M[e,d]\ne 0$ (so $K[e,d]=1$); by~\eqref{eq:reachable},
$(p\cdot e,q\cdot d)$ is reachable, which means that $B$ is admissible at
level $i+1$.

Viewing the Kronecker product $A\otimes M$ as a matrix indexed by
$(\Pset_i\times E)\times(\Qset_i\times E)$, equation~\eqref{eq:lift} exhibits
$B$ as the submatrix of $A\otimes M$ obtained by retaining only the rows
$(p,e)$ with $e\in E_p$ and the columns $(q,d)$ with $d\in F_q$.
Consequently,
\begin{equation}\label{eq:rankB}
  \rk B\le \rk(A\otimes M)=\rk A\cdot\rk M.
\end{equation}

\paragraph{Compressing each color class back to level $i$.}
Now fix a color $z\in Z$. Inside the color-$z$ slice $B_z$, sum all rows
$p\cdot e$ ($e\in E_p$) sharing the same parent $p\in\Pset_i$, and sum all
columns $q\cdot d$ ($d\in F_q$) sharing the same parent $q\in\Qset_i$. Call
the resulting compressed matrix $D_z\in\R^{\Pset_i\times\Qset_i}$. Because
$D_z$ is obtained from $B_z$ by summing disjoint groups of rows and columns
(left- and right-multiplying $B_z$ by $\{0,1\}$ parent-incidence matrices),
its rank cannot exceed that of $B_z$:
\begin{equation}\label{eq:compress}
  \rk D_z\le \rk B_z.
\end{equation}
Since every extension $(p\cdot e,q\cdot d)$ has the same color $c(p,q)$ as
$(p,q)$, we have $B_z[p\cdot e,q\cdot d]=A_z[p,q]\,M[e,d]$, and thus
\begin{equation}\label{eq:sum}
  D_z[p,q]
  =\sum_{e\in E_p}\sum_{d\in F_q} B_z[p\cdot e,\,q\cdot d]
  =A_z[p,q]\sum_{e\in E_p}\sum_{d\in F_q} M[e,d].
\end{equation}
The double sum over $(e,d)\in E_p\times F_q$ depends only on the pair of
actions $(\alpha(p),\beta(q))\in\Act\times\Act$. Denoting it by
$W[\alpha(p),\beta(q)]$, we read off the $3\times 3$ action-weight matrix
$W$ directly from~\eqref{eq:form}:
\begin{equation}\label{eq:W}
  W=
  \begin{array}{c|cc|c}
           &\send(0)&\send(1)&\receive\\ \hline
   \send(0)&c_{00}&c_{01}&1\\
   \send(1)&c_{10}&c_{11}&1\\ \hline
   \receive&1&1&w\tr Lw
  \end{array},
  \qquad w=\begin{pmatrix}1\\1\end{pmatrix}.
\end{equation}
Indeed, when one player chooses $\send(a)$ and the other chooses $\receive$,
the block $E_p\times F_q$ sums a single row or column of $I$, yielding $1$;
when both choose $\receive$, $E_p\times F_q=\{\actr_0,\actr_1\}^2$ sums all
four entries of $L$, yielding $w\tr Lw$.

To establish~\eqref{eq:step}, we therefore need a rank witness $M$ of rank
at most $2$ (so that $\rk B\le 2\rk A$ by~\eqref{eq:rankB}) for which the
entrywise rescaling $D_z[p,q]=A_z[p,q]\,W[\alpha(p),\beta(q)]$ preserves a
nonzero minor of order $\rk A_z$ in every nonzero color slice $A_z$.

\paragraph{The one-parameter rank-two witness $M_t$.}
Ideally, one would like every entry of $W$ to equal $1$, which would give
$D_z=A_z$ immediately for all $z\in Z$. However, setting $c_{00}=c_{01}=c_{10}=c_{11}=1$
forces $\rk M\ge 3$: the first two rows $(1,1,1,0)$ and $(1,1,0,1)$ of $M$
are linearly independent (due to the upper-right identity block $I$), and
every linear combination of them has equal first and second coordinates, so
the third row $(1,0,\ell_{00},\ell_{01})$ cannot lie in their span.

To drop the rank of $M$ to $2$, it suffices to perturb a single collision
entry, replacing $c_{11}=1$ on $(\acts_1,\acts_1)$ by $1+t$ for a parameter
$t>0$. Specifically, set
\[
  C_t=\begin{pmatrix}1&1\\1&1+t\end{pmatrix},
  \qquad
  C_t^{-1}=\frac{1}{t}\begin{pmatrix}1+t&-1\\-1&1\end{pmatrix}.
\]
Because the top two rows $\begin{pmatrix}C_t&I\end{pmatrix}$ of $M$ have
rank $2$, the entire $4\times 4$ matrix $M=\begin{pmatrix}C_t&I\\ I&L\end{pmatrix}$
has rank $2$ if and only if its bottom block row $\begin{pmatrix}I&L\end{pmatrix}$
is obtained from $\begin{pmatrix}C_t&I\end{pmatrix}$ by left-multiplying by
$C_t^{-1}$, which uniquely forces $L=C_t^{-1}$:
\begin{equation}\label{eq:kernel}
  M_t=\begin{pmatrix}C_t&I\\ I&C_t^{-1}\end{pmatrix}
     =\begin{pmatrix}C_t\\ I\end{pmatrix}\begin{pmatrix}I&C_t^{-1}\end{pmatrix}.
\end{equation}
The factorization~\eqref{eq:kernel} through inner dimension $2$ shows that
$\rk M_t=2$. For every $t>0$, all entries of $C_t$ and $C_t^{-1}$ are
nonzero, so $M_t$ is a valid rank witness in the sense of
Definition~\ref{def:witness}. Moreover, since the first column of $C_t$ is
$w=(1,1)\tr$, we have $C_t^{-1}w=(1,0)\tr$ and hence the silent-block sum
automatically equals $w\tr C_t^{-1}w=1$. Explicitly,
\begin{equation}\label{eq:explicit}
  M_t=
  \left(\begin{array}{cc|cc}
    1&1&1&0\\
    1&1+t&0&1\\ \hline
    1&0&1+1/t&-1/t\\
    0&1&-1/t&1/t
  \end{array}\right),
  \qquad
  W_t=
  \begin{pmatrix}
    1&1&1\\
    1&1+t&1\\
    1&1&1
  \end{pmatrix}.
\end{equation}
(In the first version of this preprint, the same family was parameterized as
$M(1-\varepsilon)$ with $\varepsilon=-t$, using nested powers of a small
parameter across rounds; here $t$ will be chosen directly from the fixed
level-$i$ matrix $A$.)

Let $P\in\{0,1\}^{\Pset_i\times\Pset_i}$ and
$Q\in\{0,1\}^{\Qset_i\times\Qset_i}$ be the diagonal indicator matrices
marking the states where Alice and Bob send bit $1$:
\[
  P[p,p]=\1[\alpha(p)=\send(1)],\qquad
  Q[q,q]=\1[\beta(q)=\send(1)].
\]
Because $W_t[\alpha(p),\beta(q)]$ equals $1+t$ when
$\alpha(p)=\beta(q)=\send(1)$ and equals $1$ on all other eight action
pairs, equation~\eqref{eq:sum} for $M=M_t$ simplifies to the affine matrix
pencil
\begin{equation}\label{eq:fold}
  D_z(t)=A_z+t\,P A_z Q
  \qquad(t>0),
\end{equation}
in which all $1/t$ poles from silent rounds have canceled out completely.

\begin{samepage}
\begin{example}\label{ex:block}
To see both the pole cancellation and why a specific value of $t$ can make a
minor vanish, restrict attention to two rows and two columns of $A_z$ where
Alice chooses $\send(1)$ on the first row and $\receive$ on the second, and
Bob takes the same actions on the two columns. Ordering each player's three
child extensions as $(\acts_1,\actr_0,\actr_1)$, the lifting~\eqref{eq:lift}
and parent summation~\eqref{eq:sum} act on the $2\times 2$ submatrix below
as
\[
  \underbrace{\begin{pmatrix}1&1\\2&1\end{pmatrix}}_{A_z}
  \ \longmapsto\
  \underbrace{\left(\begin{array}{c|cc}
    1+t&0&1\\ \hline
    0&1+1/t&-1/t\\
    2&-1/t&1/t
  \end{array}\right)}_{B_z}
  \ \longmapsto\
  \underbrace{\begin{pmatrix}1+t&1\\2&1\end{pmatrix}}_{D_z(t)}.
\]
Summing the two $\receive$ rows and columns cancels the $\pm 1/t$ silent
weights, turning the determinant $-1$ of the $2\times 2$ minor of $A_z$ into
$\det D_z(t)=t-1$, which vanishes at $t=1$ but is nonzero for every $t\ne 1$
(such as $t=2$).
\end{example}
\end{samepage}

\paragraph{Selecting one integer $t$ for all colors simultaneously.}
Recall that $A$ (and hence $P$, $Q$, and every $A_z$) is fixed at the start
of round $i+1$ and does not depend on $t$. For each $z\in Z$, let
$r_z=\rk A_z$. If $r_z=0$, put $p_z(t)=1$. If $r_z>0$, fix row and column
subsets $U_z\subseteq\Pset_i$ and $V_z\subseteq\Qset_i$ of size
$|U_z|=|V_z|=r_z$ such that $\det(A_z[U_z,V_z])\ne 0$, and define
\[
  p_z(t)=\det\bigl((A_z+t\,P A_z Q)[U_z,V_z]\bigr).
\]
Although the witness matrix $M_t$ in~\eqref{eq:kernel} has a pole at $t=0$,
the polynomial $p_z(t)$ is the determinant of an $r_z\times r_z$ matrix
whose entries are affine linear functions of $t$, so $p_z(t)\in\R[t]$ is
well defined for all $t\in\R$, has degree $\deg p_z\le r_z$, and satisfies
$p_z(0)=\det(A_z[U_z,V_z])\ne 0$.

Forming the product polynomial $p(t)=\prod_{z\in Z} p_z(t)$, we obtain
\[
  p(0)\ne 0
  \qquad\text{and}\qquad
  \deg p\le \sum_{z\in Z} r_z=\rho(A).
\]
A nonzero polynomial of degree at most $\rho(A)$ has at most $\rho(A)$
roots, so at least one positive integer $t\in\{1,2,\dots,\rho(A)+1\}$
satisfies $p(t)\ne 0$, and hence $p_z(t)\ne 0$ simultaneously for every
$z\in Z$. Fixing this integer $t$ and setting $M=M_t$, equations~\eqref{eq:rankB},
\eqref{eq:compress}, and~\eqref{eq:fold} give
\[
  \rk B\le 2\rk A
  \qquad\text{and}\qquad
  \rk B_z\ge \rk D_z(t)\ge r_z=\rk A_z\quad(z\in Z).
\]
This completes the proof of Lemma~\ref{lem:step} and Theorem~\ref{thm:rank}.\nobreak\hfill\qedsymbol

\begin{remark}[Arbitrary fields]\label{rem:fields}
Nothing in the proof uses the order or topology of $\R$. Over any infinite
field $\Lfield$, for every $t\in\Lfield\setminus\{0,-1\}$ the matrix $C_t$
has determinant $t\ne 0$, all eight entries of $C_t$ and
$C_t^{-1}=t^{-1}\begin{pmatrix}1+t&-1\\-1&1\end{pmatrix}$ are nonzero in
$\Lfield$ (as $1+t\ne 0$), and the silent-block sum is still
$t^{-1}\bigl((1+t)-1-1+1\bigr)=1$. Since $\Lfield\setminus\{0,-1\}$ is
infinite and $p(t)\in\Lfield[t]$ is a nonzero polynomial ($p(0)\ne 0$), some
$t\in\Lfield\setminus\{0,-1\}$ satisfies $p(t)\ne 0$. Moreover, for any
(possibly finite) field $\K$, embedding $\K$ into an infinite extension such
as the rational function field $\Lfield=\K(u)$ leaves the ranks of all
matrices $I_z(f)$ unchanged ($\rk_{\K} I_z(f)=\rk_{\Lfield} I_z(f)$). Hence
\[
  \sum_{z\in Z}\rk_{\K} I_z(f)\le 2^{\Ca(f)}
\]
holds over every field $\K$, matching the full field generality of the
classical Mehlhorn--Schmidt bound~\cite{MS82}.
\end{remark}

\begin{remark}[Honest adversary]\label{rem:honest}
In the \emph{honest-adversary} half-duplex model ($\Ch(f)$, introduced
in~\cite{DV25}), the adversary must deliver the \emph{same} bit
$c\in\{0,1\}$ to both players in every silent round, making
$(\actr_0,\actr_1)$ and $(\actr_1,\actr_0)$ incompatible as well. Replacing
$M_t$ in every round by the constant witness matrix
\[
  M_{\mathrm{h}}=\begin{pmatrix}
    1&1&1&0\\
    1&1&0&1\\
    1&0&1/2&0\\
    0&1&0&1/2
  \end{pmatrix}
\]
(which vanishes on all six incompatible pairs, has rank $3$ because the sum
of its first two rows equals twice the sum of its last two rows, and has
silent-block sum $1/2+1/2=1$) yields $W=\1_{3\times 3}$ and $D_z=A_z$
directly without any parameter $t$, giving the honest-adversary bound
$\sum_{z\in Z}\rk_{\R} I_z(f)\le 3^{\Ch(f)}$ from the first version of this
preprint in a few lines.
\end{remark}

\section{Complexity of Boolean inner product}\label{sec:ip}

\begin{proof}[Proof of Theorem~\ref{thm:ip}]
Put $N=2^n$, write $I_z=I_z(\IP_n)\in\{0,1\}^{\F^n\times\F^n}$ for
$z\in\{0,1\}$, and let $J$ be the $N\times N$ all-ones matrix. Define the
Sylvester--Hadamard matrix $H\in\{\pm 1\}^{\F^n\times\F^n}$ by
\[
  H[x,y]=(-1)^{\IP_n(x,y)},\qquad\text{so that}\qquad
  H=2I_0-J=J-2I_1.
\]
For illustration, when $n=2$ and $\F^2$ is ordered as $(00,01,10,11)$, we
have
\[
  I_0=\begin{pmatrix}
    1&1&1&1\\1&0&1&0\\1&1&0&0\\1&0&0&1
  \end{pmatrix},\quad
  I_1=\begin{pmatrix}
    0&0&0&0\\0&1&0&1\\0&0&1&1\\0&1&1&0
  \end{pmatrix},\quad
  H=\begin{pmatrix}
    1&1&1&1\\1&-1&1&-1\\1&1&-1&-1\\1&-1&-1&1
  \end{pmatrix}.
\]
For any two distinct rows $x\ne x'$ in $\F^n$, choose an index $j$ with
$x_j\ne x'_j$ and let $e_j\in\F^n$ be the $j$th standard basis vector; in
the inner product $\sum_{y\in\F^n} H[x,y]H[x',y]$, pairing each $y$ with
$y\oplus e_j$ flips $\IP_n(x\oplus x',y)$ and cancels the summands in pairs.
Thus $HH\tr=N\operatorname{Id}_N$, which gives $\rk_{\R} H=N$.

Because row $x=0^n$ of $I_0$ consists entirely of ones, every row of $J$
equals that row of $I_0$, so $H=2I_0-J$ implies that the row space of $H$ is
contained in the row space of $I_0$; hence $\rk_{\R} I_0=N$. Similarly,
$2I_1=J-H$ gives $\rk_{\R} I_1\ge \rk_{\R} H-\rk_{\R} J=N-1$, while row
$x=0^n$ of $I_1$ is identically zero, so $\rk_{\R} I_1=N-1$. Applying
Theorem~\ref{thm:rank} yields
\[
  2^{\Ca(\IP_n)}\ge \Phi(\IP_n)=\rk_{\R} I_0+\rk_{\R} I_1
  =N+(N-1)=2^{n+1}-1>2^n,
\]
and integrality of $\Ca(\IP_n)$ forces $\Ca(\IP_n)\ge n+1$. The matching
upper bound $\Ca(\IP_n)\le\CC(\IP_n)\le n+1$ is achieved by the classical
protocol in which Alice sends $x\in\F^n$ in $n$ rounds and Bob sends back
$\IP_n(x,y)$ in round $n+1$.
\end{proof}

\paragraph{AI Disclosure.}
ChatGPT (OpenAI, Codex) proposed selecting the round parameter via minors of
the current-level matrix and drafted an initial version of the simplified
proof from the first version of this preprint; Gemini (Google) assisted in
editing and expanding the exposition for this revision. The author
independently verified all mathematical arguments and references and takes
full responsibility for the content of the paper.

{\emergencystretch=5em

}

\end{document}